\documentclass[conference]{IEEEtran}
\IEEEoverridecommandlockouts
\usepackage{cite}
\usepackage{amsmath,amssymb,amsfonts}
\usepackage{graphicx}
\usepackage{textcomp}
\usepackage{csquotes}
\usepackage{xcolor}

\usepackage[T1]{fontenc}
\usepackage[scaled=0.95]{inconsolata}

\usepackage[hyphens]{url}

\usepackage[hidelinks]{hyperref}
\usepackage[capitalise,nameinlink]{cleveref}

\crefname{figure}{Fig.}{Figs.}
\Crefname{figure}{Fig.}{Figs.}

\def\BibTeX{{\rm B\kern-.05em{\sc i\kern-.025em b}\kern-.08em
    T\kern-.1667em\lower.7ex\hbox{E}\kern-.125emX}}

\usepackage{pbalance}

\begin{document}

\title{A Sovereign LLM Agent for Natural-Language Queries over a Wearable Analytics Platform}

\author{
\IEEEauthorblockN{Elias Grünewald$^1$*, Louis Agha-Mir-Salim$^1$, Anna Brabeck$^2$, Stefanie Schreiter$^2$, and Felix Balzer$^1$}
\IEEEauthorblockA{$^1$Institute of Medical Informatics, Charité -- Universitätsmedizin Berlin, Germany\\
$^2$Department of Psychiatry and Neurosciences (CCM), Charité -- Universitätsmedizin Berlin, Germany\\
* elias.gruenewald@charite.de}
}

\maketitle

\begin{abstract}
Consumer wearables produce continuous physiological time series, yet clinicians rarely consult them, since exploring the data requires dashboards or query languages outside the systems used at the point of care. We present an integration layer that makes wearable data queryable in natural language from within the clinical workflow. An open-source agent platform orchestrates a tool-calling large language model (LLM) that accesses a cloud-native wearable analytics platform exclusively through a narrow connector based on the Model Context Protocol, which exposes patient lookup and windowed time-series aggregation. Data sovereignty is ensured by running inference with open-weight models hosted either on the platform's Kubernetes cluster or on the institution's HPC infrastructure. Both environments are operated on-premises within the hospital, ensuring that no patient data leaves the institutional infrastructure. All components are open source. We describe the architecture, report on a functional end-to-end validation, and outline the integration with a patient data management system, to be evaluated in a registered clinical study in psychiatry.
\end{abstract}


\section{Introduction}
\noindent Consumer-grade wearables record heart rate, activity, and sleep continuously and non-invasively and extend monitoring beyond the hospital \cite{jamiesonGuideConsumergradeWearables2025}. Platforms that ingest, harmonize, and store such data at scale now exist. In previous work, we presented an event-driven, cloud-native wearable analytics platform that maps measurements to HL7 Fast Healthcare Interoperability Resources (FHIR) and persists them in a time-series store \cite{grunewald2026cnwa}. In clinical practice, however, the data are rarely used. Clinicians work in a patient data management system (PDMS), have minutes per patient, and are expected neither to operate dashboards nor to write queries against a time-series database \cite{dinh2019wearable}. Moreover, weeks of high-frequency samples cannot be inspected manually and have to be condensed into an answer to a concrete clinical question \cite{biomarkers}.

Large language models (LLMs) with tool calling are suited to this task, since the clinician asks a question and the model decides which data to retrieve and how to summarize them. In a hospital, two constraints shape the design. First, patient data must not be transferred to external model providers, which excludes commercial inference APIs and calls for locally operated, open-weight models \cite{wiest2024privacy}. Second, the model must not obtain unrestricted access to clinical data stores, so its capabilities have to be confined to a small, auditable set of operations.

\begin{figure}[t]
    \centering
    \includegraphics[width=\linewidth]{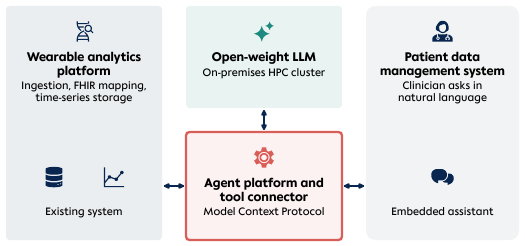}
    \caption{Integration overview.}
    \label{fig:overview}
\end{figure}

This paper presents an integration layer that addresses both constraints (\cref{fig:overview}). Our contributions are:
(i)~a connector design for LLM access to clinical time series that follows three principles (no query generation, least privilege, and server-side aggregation) and couples a wearable analytics platform with an open-source agent platform via the Model Context Protocol (MCP);
(ii)~a sovereign model-serving path in which open-weight LLMs run in the platform cluster or on the institutional high-performance computing (HPC) cluster behind a switchable gateway; and
(iii)~an open-source, declaratively deployed prototype embedded into a PDMS view, which will be evaluated in a registered clinical study.

\begin{figure*}[t]
    \centering
    \includegraphics[width=\linewidth]{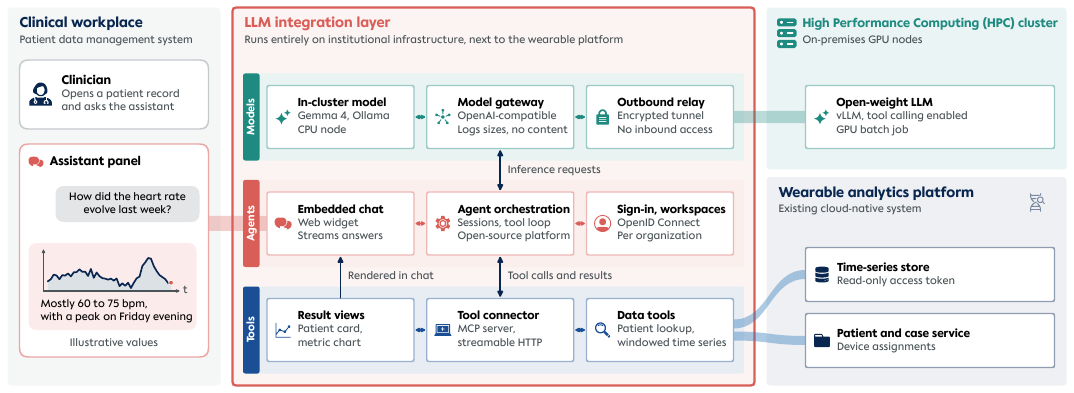}
    \caption{Architecture of the LLM integration layer. The agent platform issues inference requests to a sovereign model and tool calls to the connector; only the connector reads from the wearable analytics platform.}
    \label{fig:architecture}
\end{figure*}

\section{Related Work}
\noindent \emph{LLMs for wearable data.} Health-LLM evaluates prompting and fine-tuning for health prediction from wearable sensor data \cite{kim2024healthllm}, the Personal Health LLM derives sleep and fitness recommendations from aggregated sensor features \cite{khasentino2025phllm}, and the Personal Health Insights Agent answers open-ended questions over an individual's wearable records \cite{merrill2024phia}. These studies address model capability for consumers and assume that the data are already available to a vendor-hosted model. We address the complementary systems question of how such agents reach institutional wearable data within clinical workflows.

\emph{Local LLMs in hospitals.} Several studies show that locally deployed open-weight models can process sensitive clinical text without transferring data to third parties, for instance for structured information retrieval \cite{wiest2024privacy}. They process documents in batch settings, whereas we target interactive, tool-based access to time-series data.

\emph{Tool and application integration.} MCP standardizes how LLM applications discover and invoke external tools \cite{mcp2024spec}. Its security implications, such as over-privileged tools, are an active research topic \cite{hou2025mcp}. In clinical information systems, SMART on FHIR established the pattern of embedding third-party applications into the patient context of a record system \cite{mandel2016smart}. Our integration follows the same pattern for a conversational assistant. Closest to our work, LLM on FHIR lets patients converse with their health records \cite{schmiedmayer2024llmonfhir}, and EHRAgent answers questions over record tables by generating and executing code \cite{shi2024ehragent}. In contrast to such query- or code-generating agents, our connector offers only fixed, parameterized operations.

\section{Approach}
\noindent \Cref{fig:architecture} details the architecture. The integration layer consists of tools, agents, and models, and is deployed in the Kubernetes cluster that already hosts the wearable analytics platform \cite{grunewald2026cnwa}, at a private \textit{clinical cloud} site based on OpenStack and operated at the hospital site, in our case at Charité -- Universitätsmedizin Berlin.

\subsection{Tool Connector}
\noindent The connector is an MCP server that communicates via streamable HTTP and is the only path from the LLM to the data. It exposes different tools. \texttt{list\_patients} and \texttt{get\_patient} resolve a person by name or identifier against the platform's patient and case service, which also holds the assignment of wearable devices to cases. \texttt{get\_patient\_metric\_timeseries} accepts a patient, a time range, a metric, and an aggregation interval between one minute and one hour, and returns window averages or totals computed by the time-series store. Further tools for more advanced queries are planned.

\noindent Three design principles follow from the clinical setting: \emph{(1)~No query generation.} The model never writes database queries. Bucket names, device identifiers, and the query language remain inside the connector, which rules out a class of injection and data-exfiltration paths \cite{hou2025mcp}. \emph{(2)~Least privilege.} The connector holds a read-only credential scoped to the measurement bucket, hence the tool cannot escape the context. \emph{(3)~Server-side aggregation.} The time-series store condenses raw high-frequency samples into windowed values, so that responses remain small enough for the model context even for long observation periods. Tools additionally return structured content with a reference to a user-interface resource, so that a patient card or metric chart is rendered in the conversation.

\subsection{Agent Platform}
\noindent For agent orchestration, we deploy BayesPlatform \cite{bayesplatform2026}, an open-source platform for building multi-agent systems. It provides sign-in through any OpenID Connect provider, organizations and workspaces, configuration of agents and their MCP tool connections with encrypted credentials, session management and the tool-calling loop with streamed responses, and per-workspace usage analytics and LLM traces. We install it from its public Helm chart on a dedicated node and connect it to an identity provider in the same cluster.

\subsection{Sovereign Model Serving}
\noindent The agent platform addresses models through OpenAI-compatible endpoints. A small gateway in front of all models forwards requests to a configurable upstream, so that the serving backend can be exchanged without reconfiguring agents. The gateway logs request sizes and timings but never message content. Two upstreams are currently in use.

\emph{In-cluster model.} A Gemma~4 model with 26B parameters is served on a dedicated CPU node (32 vCPUs, 64~GB RAM) of the cluster. It requires no accelerator, at the cost of latency.

\emph{HPC-hosted model.} For larger models, we run gpt-oss-120b \cite{openai2025gptoss} with vLLM \cite{kwon2023vllm} as a GPU job on the institutional HPC cluster, using two GPUs and a context length of 65{,}536 tokens. The inference server binds to the loopback interface of the GPU node only and is reached through an outbound, key-authenticated encrypted tunnel from a relay in the platform cluster. No inbound port is opened on either side. In both variants, prompts, tool results, and model outputs remain on infrastructure operated by the institution.

\subsection{Clinical Integration}
\noindent The prototype embeds the assistant into a PDMS view, following the patient-context pattern of SMART on FHIR \cite{mandel2016smart}. The clinician opens the assistant from a patient record and sees the patient context next to the conversation. A question such as \enquote{How has this patient's heart rate evolved recently?} leads the agent to call the time-series tool for the selected patient. The answer consists of a rendered chart and a short textual summary with minimum, average, and maximum values.

\section{Discussion}
\noindent \emph{Status and validation.} The complete pipeline is operational. We validated it functionally with both serving backends. Tool calls, the round trip of tool results, response streaming, and the rendering of result views work end to end against the time-series store of the platform, using synthetic patient records and test recordings. We have not yet conducted a quantitative evaluation. Open questions concern the correctness of tool selection and arguments, the faithfulness of generated summaries to the retrieved values, latency under concurrent sessions, and usability for clinicians. Faithfulness is the most important one, as summaries may influence clinical reasoning. Rendering the retrieved series next to the generated text lets the clinician verify each statement against the data.

\emph{Scalability.} The design addresses scalability in four ways. Aggregation is pushed down to the time-series store, so that response sizes are independent of the raw data volume. The connector and the agent platform keep their state in PostgreSQL and Redis and can be replicated. The agent platform and the in-cluster model run on dedicated, declaratively provisioned node pools, isolated from the ingestion workload. The gateway decouples agents from model serving, which scales with the GPUs of the HPC cluster.

\emph{Limitations.} The connector currently uses a single service credential. Queries are not yet restricted to the patients of the signed-in clinician, and tool calls are not recorded in a dedicated audit trail. We plan to propagate the clinician's identity and the patient context from the PDMS to the connector. The tools currently cover heart rate and exercise time, while further metrics can be added without changing the architecture.

\emph{Outlook.} The integration with the PDMS is prepared and will be tested in a first clinical study on wearables in psychiatry (AWEAR-PSY),\footnote{German Clinical Trials Register, DRKS00040854: \url{https://drks.de/search/de/trial/DRKS00040854}} which provides the setting for the evaluation outlined above. All components, including the wearable analytics platform, the agent platform, and the deployment manifests, are available as open source software.\footnote{\url{https://github.com/WearableAnalytics}}

\section*{Acknowledgment}
\footnotesize{
This work was partly funded by the \enquote{Wearables: From pilot phase to patient care} project at Charité -- Universitätsmedizin Berlin.
This work was supported within the German Network for Bioinformatics Infrastructure (de.NBI) and ELIXIR-DE (Forschungszentrum Jülich and W-de.NBI-001, W-de.NBI-004, W-de.NBI-008, W-de.NBI-010, W-de.NBI-013, W-de.NBI-014, W-de.NBI-016, W-de.NBI-022). The authors acknowledge the Scientific Computing of the IT Division at the Charité -- Universitätsmedizin Berlin for providing computational resources.

We thank Bayes Impact for co-developing the prototype.\footnote{https://www.bayesimpact.org}

Generative AI tools were used to assist in drafting and editing the manuscript and in preparing the figures. The authors reviewed all content and take full responsibility for it.
}

\bibliographystyle{IEEEtran}
\bibliography{bibliography}

\end{document}